\documentclass[fleqn,10pt]{wlscirep}
\usepackage[utf8]{inputenc}
\usepackage[T1]{fontenc}
\usepackage{subfigure}

\title{Estimating Multi-Omics Gene-microRNA Modules in Metastatic Colorectal Cancer through Complex Networks, Machine Learning Approaches and Higher-Order Interactions}

\author[1,$\dagger$]{Aldo Rizzo}
\author[1,2,$\dagger$]{Domenico Pomarico}
\author[3,*]{Grazia Serino}
\author[3,*]{Emanuele Piccinno}
\author[3]{Viviana Scalavino}
\author[1,2]{Sebastiano Stramaglia}
\author[2,4]{Sabina Tangaro}
\author[1,2]{Roberto Bellotti}
\author[2,5,$\ddagger$]{Nicola Amoroso}
\author[1,2,$\ddagger$]{Alfonso Monaco}
\affil[1]{Dipartimento Interuniversitario di Fisica, Universit\`a degli Studi di Bari Aldo Moro, Bari, I-70126, Italy}
\affil[2]{Istituto Nazionale di Fisica Nucleare, Sezione di Bari, Bari, I-70126, Italy}
\affil[3]{National Institute of
Gastroenterology S. De Bellis, IRCCS Research Hospital, Castellana Grotte, BA, Italy}
\affil[4]{Dipartimento Di Scienze Del Suolo, Della Pianta e Degli Alimenti (DISSPA), Universit\`a degli Studi di Bari Aldo Moro, Bari, I-70125, Italy}
\affil[5]{Dipartimento di Farmacia-Scienze del Farmaco, Universit\`a degli Studi di Bari Aldo Moro, Bari, I-70125, Italy}

\affil[*]{grazia.serino@irccsdebellis.it,
emanuele.piccinno@irccsdebellis.it}

\affil[$\dagger$]{these authors contributed equally to this work}
\affil[$\ddagger$]{these authors contributed equally to this work}

\begin{abstract}
The integration of heterogeneous molecular data represents a major challenge in the study of complex diseases such as colorectal cancer. In this work, we propose two complementary approaches for estimating interaction strengths between genes and microRNAs and identifying biologically meaningful multi-omics modules associated with metastatic status. Both approaches model gene–microRNA relationships as weighted bipartite networks and apply a community detection algorithm, followed by feature-selection, in order to identify heterogeneous communities comprising variables from both molecular layers. They differ in how interaction strengths are estimated: the first derives them from pairwise Pearson anticorrelations, whereas the second infers them based on how the full set of molecular variables jointly contributes to the latent representation learned by a Gaussian–Bernoulli Restricted Boltzmann Machine (RBM). In addition, higher-order dependencies within the identified modules are investigated using O-information, revealing pervasive synergistic interactions among genes and microRNAs. The proposed framework demonstrates how the combination of machine learning and complex network analysis can uncover coordinated regulatory patterns in multi-omics data and provide insights into the molecular mechanisms underlying colorectal cancer metastasis.
\end{abstract}
\begin{document}

\pagecolor{white}

\flushbottom
\maketitle
%
%


\section*{Introduction}


Gene expression is the process through which the genetic information encoded in DNA is converted into functional molecular products that determine cellular structure, behavior, and phenotype \cite{alberts2014,watson2014,alberts2019}. This process is regulated at multiple levels, from transcription and RNA maturation to translation and post-transcriptional control mechanisms \cite{lewin2017,berg2015}. Among the various regulators of gene expression, microRNAs (miRNAs) have attracted considerable attention due to their ability to modulate the expression of numerous target genes simultaneously, contributing to the fine-tuning of cellular regulatory networks \cite{bartel2004micrornas,ambros2004,filipowicz2008mechanisms}. Acting primarily through mRNA degradation or translational repression, miRNAs represent an important layer of post-transcriptional regulation and have been implicated in a wide range of physiological and pathological processes \cite{kim2009,lewis2005}. 

The advent of high-throughput expression profiling technologies has enabled the simultaneous measurement of thousands of genes and regulatory RNAs, providing unprecedented opportunities to investigate complex biological systems \cite{schena1995,brown1999,lockhart1996}. In particular, microarray platforms have been extensively used to characterize transcriptomic alterations associated with disease progression and clinical outcome \cite{irizarry2003,leek2010}. Integrating gene and miRNA expression data is especially informative because miRNAs predominantly act as negative regulators of gene expression, making coordinated and potentially anti-correlated expression patterns biologically meaningful \cite{bartel2004micrornas,filipowicz2008mechanisms}. 

Colorectal carcinoma (CRC) represents one of the most common and lethal cancers worldwide, and its progression is driven by the accumulation of genetic and epigenetic alterations affecting multiple molecular pathways \cite{brenner2014}. A crucial aspect of CRC biology is metastasis, a multistep process responsible for the majority of disease-related deaths and a major determinant of prognosis and therapeutic strategy \cite{vancutsem2016}. Given the molecular heterogeneity of CRC, the identification of expression signatures associated with metastatic behavior is unlikely to rely on individual biomarkers alone and instead requires the analysis of complex regulatory networks involving both coding and non-coding transcripts. 

The high dimensionality and complexity of transcriptomic datasets make machine learning a valuable analytical framework for extracting biologically relevant patterns and developing predictive models \cite{russellnorvig2020, mitchell1997, Pomarico2025, pomarico2025grokkingentanglementtransitiontensor}. In supervised learning, algorithms learn relationships between molecular features and known clinical outcomes, with the objective of generalizing these relationships to unseen samples \cite{bishop2006,hastie2009}. Robust model evaluation strategies, such as cross-validation, are essential to obtain reliable estimates of predictive performance and to limit overfitting, particularly in biomedical datasets characterized by relatively small sample sizes and large numbers of variables \cite{kohavi1995,james2013}. 

Among the most widely used machine learning approaches for classification tasks are Decision Trees, Random Forests, and Support Vector Machines \cite{breiman1984,breiman2001,cortes1995}. These methods combine predictive power with varying degrees of interpretability and have been successfully applied to genomic and transcriptomic data analysis. In addition to these discriminative approaches, generative models such as Restricted Boltzmann Machines (RBMs) provide a complementary perspective by learning probabilistic representations of the underlying data distribution \cite{ackley1985learning,fischer2012introduction,hinton2010guide}. Owing to their ability to model complex dependencies and uncover latent features in high-dimensional datasets, RBMs are particularly well suited to transcriptomic applications, where the number of molecular variables greatly exceeds the number of available samples. In this work, RBMs are employed as a representation-learning tool to extract latent patterns from integrated gene and miRNA expression profiles, with the aim of capturing biologically meaningful regulatory structures that may not be directly observable in the original feature space. The learned representations are subsequently exploited to support classification analyses and to investigate molecular signatures associated with metastatic colorectal carcinoma. 

Motivated by these considerations, this work investigates the integration of gene and miRNA expression profiles in colorectal carcinoma using machine learning methodologies. By combining molecular regulatory information with advanced computational models, the study aims to identify transcriptomic patterns associated with metastatic status and to assess their potential utility for predictive and biological interpretation.

\section*{Materials}

\subsection*{Datasets} 

Gene and microRNA expression data were obtained from the Gene Expression Omnibus (GEO) repository of the National Center for Biotechnology Information (NCBI). Specifically, data were retrieved from the SuperSeries GSE81986, associated with the study \textit{“An FFPE-based prognostic signature to predict metastasis in stage I/II microsatellite stable colorectal cancer”}. This collection includes transcriptomic profiles from patients affected by early-stage colorectal carcinoma and provides both mRNA and microRNA expression measurements obtained from independent experimental platforms. Two datasets from the SuperSeries were used. The first dataset, GSE81980, contains mRNA expression profiles generated using the Affymetrix Human Genome U133 Plus 2.0 Array platform (GPL570). The second dataset, GSE81981, contains microRNA expression profiles generated using the Agilent Human miRNA platform (GPL20712). The expression data available through GEO had already undergone platform-specific preprocessing. For the mRNA dataset, Affymetrix probe intensities were processed using the Robust Multi-array Average (RMA) procedure and subsequently corrected for batch effects using ComBat. For the microRNA dataset, preprocessing included quantile normalization, log$_2$ transformation, removal of probes with missing values in more than 50\% of samples, and ComBat batch-effect correction. These procedures were originally applied to improve data comparability and reduce non-biological technical variability \cite{irizarry2003,leek2010}. 

\subsection*{Cohort Construction} 

Expression matrices and associated sample metadata were extracted from GEO. Since gene and microRNA profiles were stored in separate datasets, samples were matched using the \textit{title} identifier field available in the GEO metadata. Only samples present in both datasets were retained, thereby obtaining a common cohort for integrative analyses. For the mRNA dataset, the GEO matrix was provided at the Affymetrix probe level. Probe identifiers were mapped to gene symbols using the GPL570 platform annotation. Probes lacking a corresponding gene annotation were removed, whereas expression values of multiple probes mapping to the same gene were averaged to obtain a gene-level representation. No analogous aggregation step was required for the microRNA dataset, as variables were already annotated at the miRNA level. Following sample matching and probe annotation, the expression matrices were transposed so that rows represented samples and columns represented molecular variables. The final gene expression matrix consisted of 148 samples and 21,357 genes, whereas the microRNA expression matrix consisted of the same 148 samples and 433 microRNAs. According to the available clinical metadata, the cohort included 99 metastasis-negative samples and 49 metastasis-positive samples. 

\subsection*{Data Preprocessing} 

Prior to integrative analyses, additional preprocessing steps were applied. For gene expression data, feature reduction was performed using the median absolute deviation (MAD), retaining the 25\% most variable genes across samples. This filtering approach, commonly adopted in transcriptomic studies, preserves the most informative variables while reducing dimensionality and limiting the impact of unstable associations arising from extremely large feature spaces \cite{xu2026emt}. Following MAD filtering, the gene expression matrix was reduced from 21,357 to 5,339 genes. No equivalent variability-based filtering was applied to the microRNA dataset because of its substantially smaller dimensionality. Instead, a signal-quality filter was evaluated by retaining only microRNAs with expression values greater than 3 in at least 50\% of the samples. All 433 microRNAs satisfied this criterion and were therefore retained for subsequent analyses. Finally, gene and microRNA expression matrices were standardized independently using z-score transformation. This procedure places all variables on a comparable numerical scale, preventing features with larger variances from disproportionately influencing downstream computational analyses.

\section*{Results}

\begin{figure}[!t]
    \centering
    \includegraphics[width=0.98\linewidth]{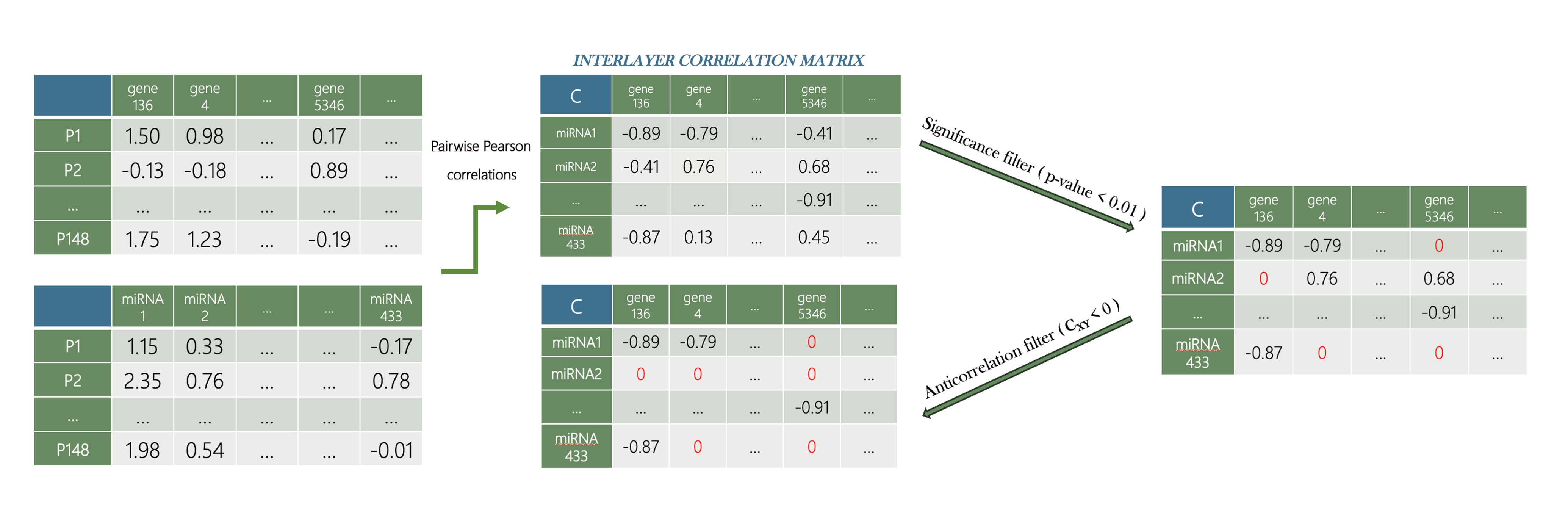}
    \caption{Construction of the inter-layer correlation matrix from pairwise Pearson correlations between microRNA and gene expression profiles, followed by the filtering procedure applied to the inter-layer correlation matrix, i.e. statistical significance filtering with selection of anticorrelations.}
    \label{fig:interlayer}
\end{figure}

Starting from the preprocessed matrices, we developed two complementary strategies to identify heterogeneous gene–miRNA clusters, differing primarily in how inter-layer relationships are estimated.

\subsection*{Pearson Correlation}

The first approach is based on the use of the Pearson correlation coefficient. The rationale behind this first strategy is that negatively correlated gene–miRNA pairs are more likely to reflect inhibitory regulatory interactions. Therefore, Pearson correlation is employed as an initial estimate of the interaction strength between the two molecular layers.

The procedure is organized as follows:
\begin{enumerate}[label=\arabic*), labelindent=0pt, leftmargin=*, align=left]
\renewcommand{\labelenumi}{\arabic{enumi})}
\item \textbf{Inter-layer correlation matrix.} For each miRNA--gene pair, the Pearson correlation coefficient was computed between the corresponding expression profiles across the 148 samples. An inter-layer correlation matrix \(C\), of size \(433 \times 5339\), was thus obtained, in which each row corresponds to a microRNA and each column to a gene. The generic element \(C_{ij}\) represents the correlation coefficient between the \(i\)-th microRNA and the \(j\)-th gene. This step is schematized in Figure \ref{fig:interlayer}.

\item \textbf{Matrix filtering.} Two successive filters were applied to the matrix \(C\). The first concerns statistical significance: only correlations with a \(p\)-value lower than 0.01 were retained, thereby reducing the matrix to the statistically more reliable associations and excluding those that were weak or due to random fluctuations. The second filter concerns the sign of the correlation coefficient: among the statistically significant correlations, only anticorrelations were retained, namely pairs with \(C_{ij}<0\). This choice has a biological motivation, since in the context of the relationships between the two molecular levels, an inverse relationship is compatible with a possible regulatory role of microRNAs on gene expression. At the end of this phase, a filtered inter-layer matrix was obtained, containing exclusively statistically significant anticorrelations between the two levels. This step is schematized in Figure \ref{fig:interlayer}.

\begin{figure}[!t]
    \centering
    \includegraphics[width=0.98\linewidth]{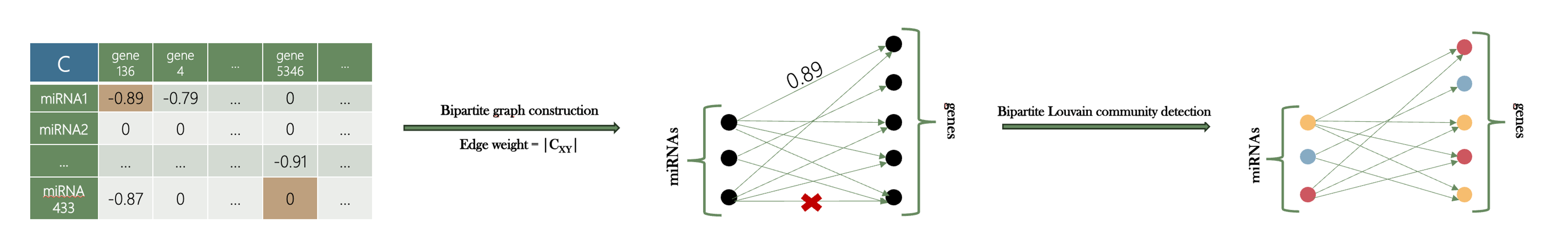}
    \caption{Scheme of the construction of the weighted bipartite graph from the filtered inter-layer correlation matrix, where non-zero absolute correlation values are assigned as edge weights, whereas zero entries correspond to absent edges, followed by the application of the bipartite Louvain community detection algorithm to the weighted bipartite graph. Different colors schematically indicate the heterogeneous communities identified by the algorithm.}
    \label{fig:bipartite}
\end{figure}

\item \textbf{Weighted bipartite graph.} The next step consisted in the construction of a weighted bipartite graph, whose two partitions are constituted by microRNAs and genes. The edges and their corresponding weights were defined starting from the filtered inter-layer correlation matrix: each non-zero value of the matrix generates an edge between the corresponding microRNA and gene, and the value itself constitutes its weight. Since after filtering all retained coefficients are negative, and since the community detection algorithm applied in the next step requires positive weights, their absolute value was considered. The weight of each edge thus represents the intensity of the selected relationship, while the inverse nature of the association is already implicit in the choice of retaining only anticorrelations. In this way, positive weights are obtained without altering the meaning of the relationships considered. This step is shown in Figure \ref{fig:bipartite}.

\item \textbf{Community detection.} The Louvain community detection algorithm, in its bipartite version, was applied to the weighted bipartite graph thus constructed, identifying heterogeneous clusters of nodes more densely connected to each other than to the rest of the network. This step is schematized in Figure \ref{fig:bipartite}.

\item \textbf{Clusters filtering.} The clusters obtained were subsequently evaluated on the basis of a biological significance constraint related to their size: only clusters with a number of elements between 4 and 100 were considered relevant. The lower limit excludes groups that are too small to represent an informative biological structure, whereas the upper limit excludes groups that are excessively large and difficult to interpret. At the output of community detection, all clusters already satisfied the lower limit, since no group with fewer than 4 elements had been obtained; the upper limit, instead, still had to be satisfied. To this end, the Boruta feature selection algorithm was applied within each cluster, with a dual role. On the one hand, it selects in each cluster the genes and microRNAs most relevant with respect to the metastatic status of the samples, isolating the most informative elements for distinguishing between the presence and absence of metastases. On the other hand, by reducing each cluster to the selected elements only, it decreases its cardinality, with the aim of bringing within the threshold of 100 elements the clusters that initially exceeded it. Since the reduction performed by Boruta modifies the size of the clusters, both limits were verified again after selection. A cluster could in fact have fallen below 4 elements and therefore have to be discarded; at the same time, a very large cluster could have retained more than 100 elements even after Boruta. In the present case, neither of these two possibilities occurred: all clusters remained within the expected interval, simultaneously satisfying both the lower and upper limits. 



\begin{table}[!t] \centering \caption{Final heterogeneous clusters identified by the Pearson correlation-based method.} \label{tab:pearson_clusters} \small \begin{tabular}{p{2cm} p{3cm} p{9cm}} \hline \textbf{Total Features} & \textbf{miRNA} & \textbf{Genes} \\ \hline 13 & hsa-miR-574-5p & ACOT8, COPRS, DNMT3B, ELAPOR1, G6PC3, G6PD, IPW, NFDD4, NUP85, PDCD4, SCAND1, TTI1 \\ \hline 15 & hsa-miR-6717-5p & ATP6AP1-DT, ATP6V0E2, CASK, CHCHD7, FAM120C, FMR1, MIR550A3HG, PDRG1, RFLNA, SLC26A3, SLC30A2, SPON2, TOMM34, ZNFX1 \\ \hline \end{tabular} \end{table}

\item \textbf{Final clusters.} At the end of the selection, only the clusters that remained heterogeneous were retained, namely those that, after the application of Boruta, still contained both microRNAs and genes. This criterion ensures consistency with the objective of the analysis, aimed at identifying mixed groups of genes and microRNAs jointly associated with metastatic status. At the end of the entire procedure, two final heterogeneous clusters were obtained, with cardinalities 13 and 15, whose composition in terms of genes and microRNAs is reported, through the corresponding identifiers, in Table \ref{tab:pearson_clusters}.

\end{enumerate}

\subsection*{Restricted Boltzmann Machines}

The second approach differs from the previous one concerning the construction of the inter-layer matrix. In the method based on the Pearson correlation coefficient, each element of the matrix is obtained by directly comparing the expression profile of a single microRNA with that of a single gene. In that case, one can properly speak of a correlation matrix, since each value corresponds to a statistical coefficient computed on a pair of heterogeneous variables. In this second method, instead, no direct measure of correlation between miRNA-gene pairs is computed. The elements of the matrix are derived from the structure of the weights learned by a RBM, thus describing relationships inferred through the latent representation of the model. For this reason, in this case, it is more appropriate to speak of an interaction matrix. 

The procedure for its construction is organized into the following steps:
\begin{enumerate}[label=\arabic*), labelindent=0pt, leftmargin=*, align=left]
\renewcommand{\labelenumi}{\arabic{enumi})}
\item \textbf{Joint dataset construction and RBM training.} Gene expression data and microRNA expression data were combined into a single sample-variable matrix. In this way, each sample is described by a single expression vector simultaneously containing the information from the two molecular levels. This matrix was used to train a Gaussian-Bernoulli Restricted Boltzmann Machine, chosen according to the nature of the units composing the network: the visible units represent the expression levels of both genes and microRNAs and therefore take real values, whereas the hidden units are binary variables associated with shared latent factors, able to capture common configurations among molecular variables. This distinction motivates the use of a Gaussian-Bernoulli RBM, suitable for modeling continuous data in the visible layer through a binary latent representation. The RBM used 300 hidden units, selected as a pragmatic compromise between representational capacity and computational cost. Too small a number could have limited the richness of the latent structures describable by the RBM, whereas an excessive number would have increased the training cost and the complexity of the model. The choice of 300 hidden units therefore makes it possible to introduce a sufficiently expressive latent space, while at the same time keeping the ratio between visible units, hidden units, and available computational resources under control. This step is illustrated in Figure \ref{fig:join}.

\begin{figure}[!t]
    \centering
    \includegraphics[width=0.9\linewidth]{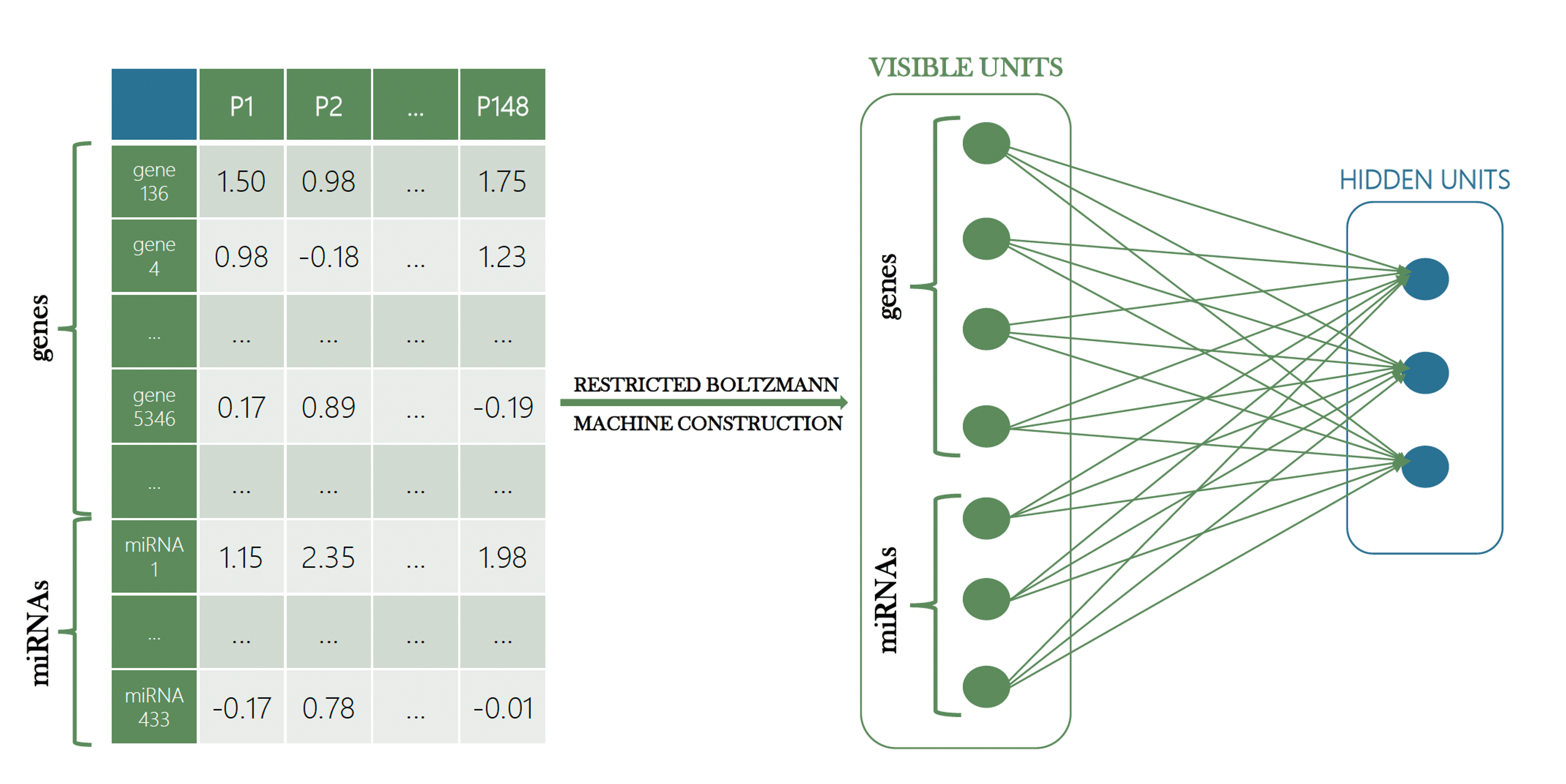}
    \caption{Scheme of the construction of the joint dataset and training of the RBM, in which gene and microRNA expression data are used as the visible layer of the model.}
    \label{fig:join}
\end{figure}

\item \textbf{Weight extraction and filtering.} Once training was completed, a generic hidden unit \(h_\alpha\) was fixed and the weights connecting it to all visible units, namely genes and microRNAs, were considered. These weights make it possible to evaluate the contribution of each biological variable to the latent factor associated with \(h_\alpha\), both in terms of intensity and sign. In particular, a high positive weight indicates that the considered visible variable tends to favor the activation of the hidden unit, whereas a high negative weight in absolute value indicates, conversely, an inhibitory contribution with respect to its activation. Starting from this list of weights, relative to the hidden unit considered, positive contributions are separated from negative ones. Within each of the two subsets, a selection criterion based on intensity is then applied. Among positive weights, only those above the ninety-fifth percentile of the corresponding distribution are retained; among negative weights, instead, the same threshold is applied to the absolute values, so as to select the negative contributions with the largest magnitude. In this way, for the fixed hidden unit, only the strongest connections with the visible variables are retained, while keeping the information on the sign of the contribution separate. This step is illustrated in Figure \ref{fig:weight_filter}.

\begin{figure}[!t]
    \centering
    \includegraphics[width=0.9\linewidth]{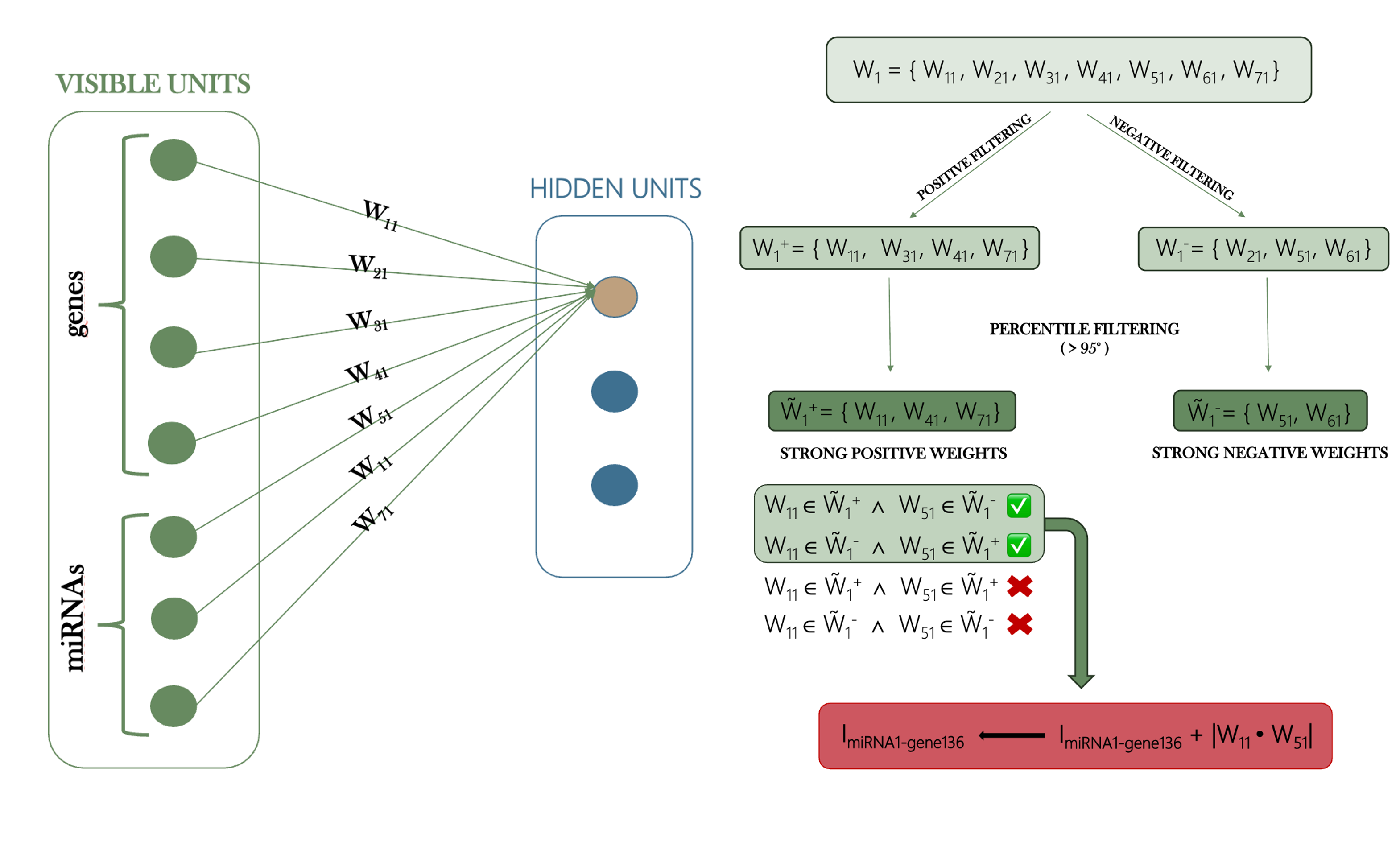}
    \caption{Scheme of the extraction and filtering of the weights for a single hidden unit. In the example, \(W_1\) denotes the list of weights connecting the visible units to the first hidden unit. Starting from this list, the subset of positive weights, \(W_1^+\), and the subset of negative weights, \(W_1^-\), are distinguished. After applying the criterion based on the ninety-fifth percentile, \(\widetilde{W}_1^+\) and \(\widetilde{W}_1^-\) are obtained, collecting respectively the positive and negative weights of greatest intensity. The analysis of the weights drives the update of the interaction matrix for a microRNA--gene pair with respect to a fixed hidden unit. The two weights associated with each pair are compared with the selected lists \(\widetilde{W}_1^+\) and \(\widetilde{W}_1^-\). Among the four possible configurations, only those with weights of opposite sign determine the update of the element \(I_{ij}\).}
    \label{fig:weight_filter}
\end{figure}

\item \textbf{Pairwise sign analysis and matrix update.} For each miRNA--gene pair \((m_i,g_j)\), the two weights \(w_{m_i,h_\alpha}\) and \(w_{g_j,h_\alpha}\), which respectively connect the microRNA \(m_i\) and the gene \(g_j\) to the hidden unit \(h_\alpha\) considered, are taken into account. At this point, it is checked whether both weights have been selected according to the intensity criterion adopted in the previous step. If this condition is satisfied, the sign of the two contributions is analyzed, verifying to which of the previously obtained lists each weight belongs. Pairs for which both selected weights had the same sign were discarded, whereas pairs with opposite signs were retained as candidates for inverse relationships. For retained pairs, the interaction score was incremented by the absolute product of the two weights. The summed quantity measures the joint intensity of the two antagonistic contributions, and is greater the larger both weights are in magnitude, that is, the more clearly gene and microRNA contribute in opposite ways to the same latent factor. This step, referring to a single pair of biological variables, is shown in Figure \ref{fig:weight_filter}.


\item \textbf{Iteration over hidden units.} The steps described in points 2 and 3 are repeated for all hidden units of the RBM. In this way, the contributions associated with the same microRNA--gene pair \((m_i,g_j)\), with respect to different hidden units, accumulate in the same element \(I_{ij}\) of the matrix. A high value of \(I_{ij}\) therefore reflects both the recurrence of the pair with respect to multiple hidden units and the intensity of the contributions associated with these latent configurations. At the end of the procedure an inter-layer interaction matrix is obtained, whose rows correspond to microRNAs and whose columns to genes. The element \(I_{ij}\) thus represents the overall intensity with which the microRNA--gene pair \((m_i,g_j)\) emerges from the latent structure of the RBM as a candidate for a possible inverse relationship.


\end{enumerate}

Unlike the Pearson pipeline, the RBM interaction matrix requires no additional post-hoc filtering: the 95th-percentile threshold selects the strongest latent contributions, while the opposite-sign criterion incorporates the search for candidate inverse relationships directly during matrix construction. These weights should nevertheless not be interpreted as direct anticorrelations.

Once the interaction matrix has been obtained, the subsequent steps coincide with those applied in the previous method: construction of the weighted bipartite graph, application of the Louvain community detection algorithm in its bipartite version, evaluation of the clusters with respect to the biological significance constraint, and final selection through Boruta, used both to identify the most informative features with respect to metastatic status and to bring any excessively large clusters within the required threshold. At the end of the entire procedure, two final heterogeneous clusters were obtained, with cardinalities 17 and 13, whose composition in terms of genes and microRNAs is reported, through the corresponding identifiers, in Table \ref{tab:rbm_clusters}.


\begin{table}[!t] \centering \caption{Final heterogeneous clusters identified by the RBM-based method.} \label{tab:rbm_clusters} \small \begin{tabular}{p{2cm} p{3cm} p{10cm}} \hline \textbf{Total Features} & \textbf{miRNA} & \textbf{Genes} \\ \hline 17 & hsa-miR-574-5p & ACOT8, AQP3, ATP8B1, CDK5RAP1, HERC5, IPW, KIF3B, MAFF, MATN2, MIR550A3HG, PDCD4, PXMP4, RNF183, SCAND1, SEMA4B, STXBP5 \\ \hline 13 & hsa-miR-6717-5p,\newline hsa-miR-10a-5p & ADRM1, AGR3, C9orf152, CDK4, CTSA, EDEM3, EFNB2, GPS1, L1CAM, MTLN, PDRG1 \\ \hline \end{tabular} \end{table}

\subsection*{O-Information}

To further characterize the higher-order dependency structure underlying the Pearson- and RBM-derived clusters, O-information was computed for all triplets composed of one gene and two microRNAs. Because the sign of O-information distinguishes between redundancy-dominated and synergy-dominated multivariate interactions, its distribution provides insight into whether the identified molecular modules are primarily organized through synergistic information-sharing mechanisms. Since the main objective of the present analysis is to investigate the emergence of silencing effects within gene-microRNA regulatory modules, we restrict our attention to the statistics of triplets yielding negative O-information values. Consequently, positive O-information values, which correspond to redundancy-dominated interactions, are not further analyzed, even when present in the distributions, and the discussion is focused exclusively on the synergistic component of the higher-order dependency structure.

\begin{figure}[!t] 
\centering 
\subfigure[]{\includegraphics[width=0.95\linewidth]{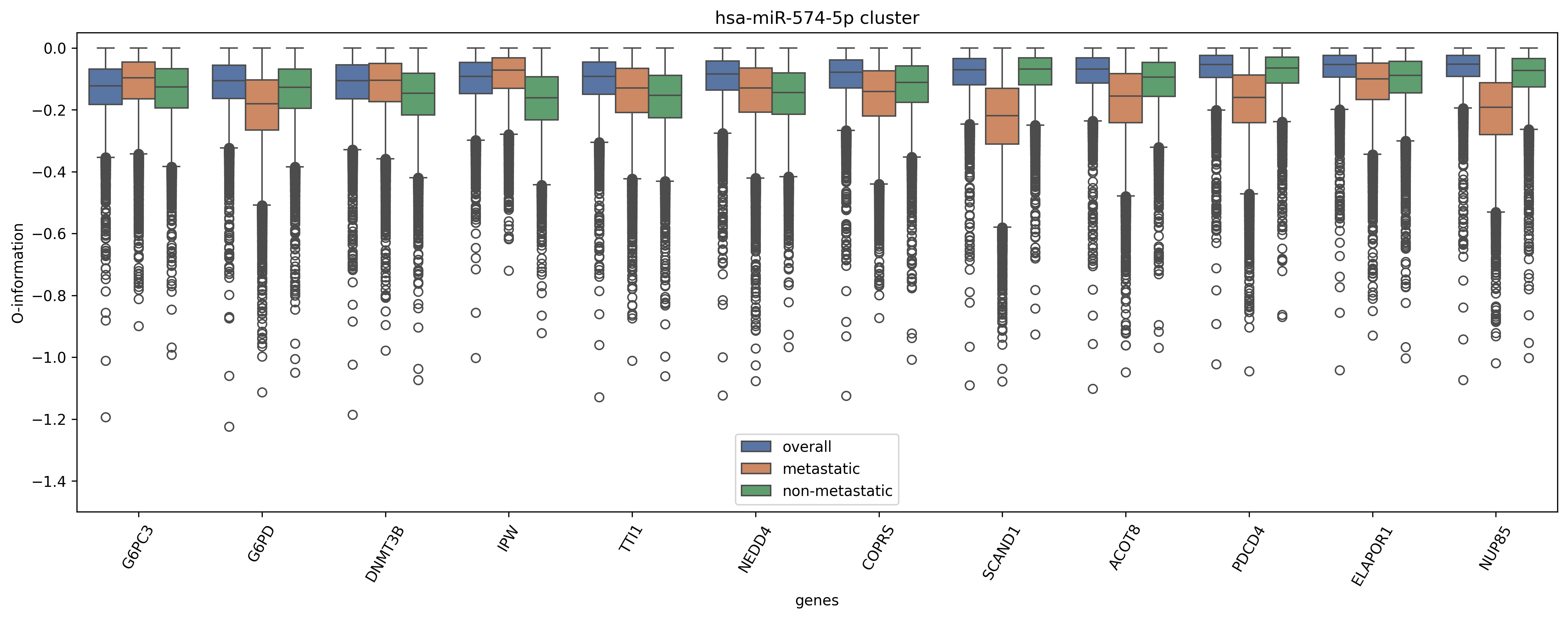}} 
\subfigure[]{\includegraphics[width=0.95\linewidth]{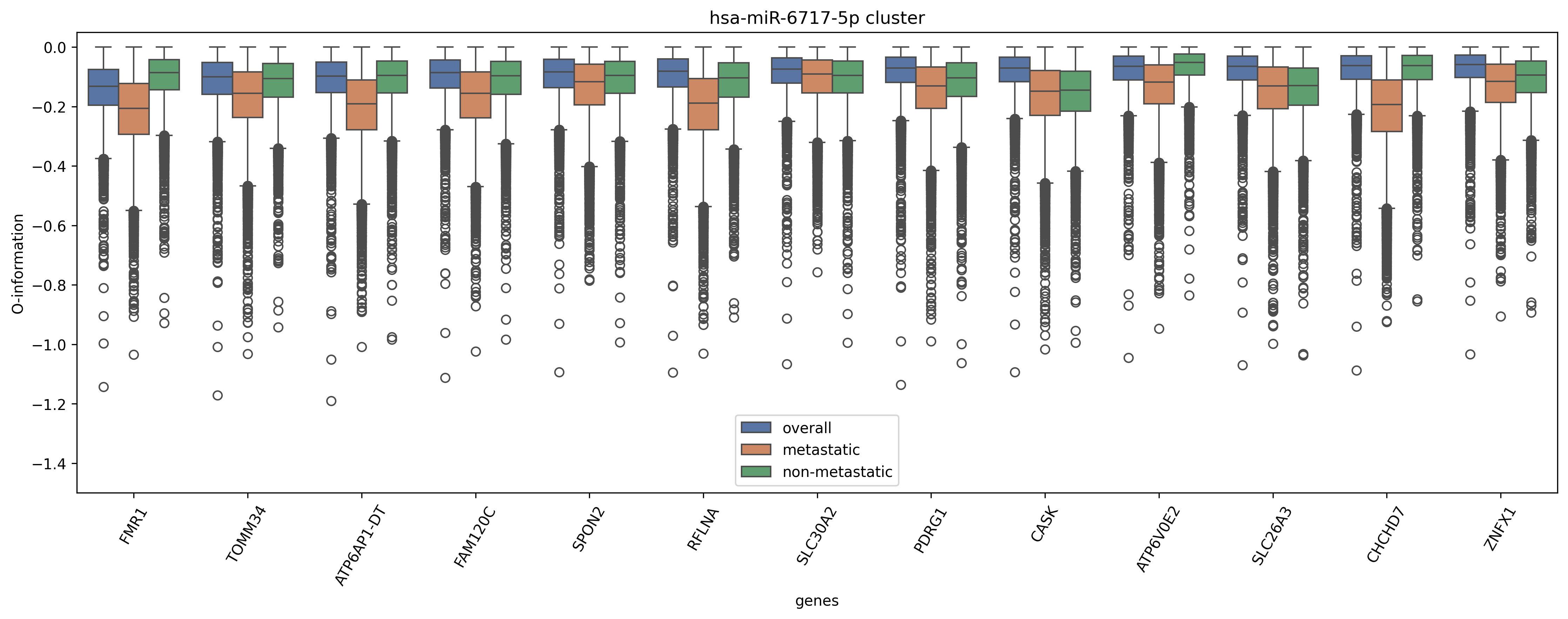}} 
\caption{Distribution of O-information values for triplets composed of genes from the Pearson-derived cluster of hsa-miR-574-5p in panel (a) and hsa-miR-6717-5p in panel (b). Distributions are shown for the complete cohort (blue), metastatic samples (orange), and non-metastatic samples (green). Within each panel, genes are ordered from left to right according to the absolute value of the median O-information computed on the complete cohort.} \label{fig:oi_pearson} 
\end{figure}

Figures~\ref{fig:oi_pearson} report the distributions of O-information values obtained for triplets involving genes belonging to the Pearson-derived clusters centered on hsa-miR-574-5p and hsa-miR-6717-5p, respectively. For visualization purposes, genes within each panel are ranked from left to right according to the absolute value of the median O-information observed in the complete cohort. This ordering facilitates the comparison of the relative contribution of each gene to the higher-order dependency structure of the cluster while maintaining a common reference across the metastatic and non-metastatic subsets. The median O-information remains substantially below zero for every analyzed gene, both in the complete cohort and after stratification according to metastatic status. In other words, the information carried by a given variable cannot be fully explained by pairwise relationships with the remaining variables but emerges from the joint contribution of all three components of the triplet.

For genes belonging to the hsa-miR-574-5p cluster (Figure~\ref{fig:oi_pearson}(a)), the central portions of the distributions are relatively compact, with median values generally ranging between approximately $-0.2$ and $-0.05$. Nevertheless, all genes exhibit extended lower tails, with several triplets reaching O-information values below $-1.0$. These strongly negative values suggest the existence of subsets of gene--miRNA--miRNA combinations characterized by particularly pronounced synergistic interactions. The persistence of this pattern in both metastatic and non-metastatic samples indicates that synergy is a stable structural feature of the cluster rather than a phenomenon restricted to a specific clinical subgroup. A similar behavior is observed for genes belonging to the hsa-miR-6717-5p cluster (Figure~\ref{fig:oi_pearson}(b)). Once again, the distributions are largely concentrated below zero and exhibit comparable dispersion patterns. Although modest differences in median values can be observed among genes, the overall structure remains remarkably homogeneous. This finding suggests that the synergistic organization identified in the cluster is not driven by a small number of exceptional genes but instead represents a distributed property shared by most molecular variables belonging to the hsa-miR-6717-5p module.

Comparison between metastatic and non-metastatic samples reveals only modest shifts of the distributions. In both clusters, the ordering of genes according to their median O-information changes slightly after stratification. This observation indicates that the higher-order dependency structure is largely preserved across clinical conditions. Thus, metastatic status appears to modulate the intensity of specific interactions rather than fundamentally altering the synergistic nature of the identified modules. Another relevant feature is the combination of relatively compact interquartile ranges and numerous lower-tail outliers. This pattern suggests that most triplets display a moderate but consistent level of synergy, while a smaller subset exhibits substantially stronger synergistic behavior. Such heterogeneity is consistent with the expectation that only specific combinations of genes and microRNAs participate in tightly coordinated regulatory programs.

The O-information analysis indicates that the Pearson-derived clusters are characterized by pervasive synergistic higher-order interactions. Rather than being explained solely by pairwise gene--miRNA anticorrelations, the identified modules appear to contain non-trivial multivariate dependencies involving simultaneous contributions from multiple molecular components. The persistence of predominantly negative O-information values in both metastatic and non-metastatic samples further suggests that such synergistic organization constitutes an intrinsic property of the detected gene--miRNA communities.

\begin{figure}[!t] 
\centering 
\subfigure[]{\includegraphics[width=0.95\linewidth]{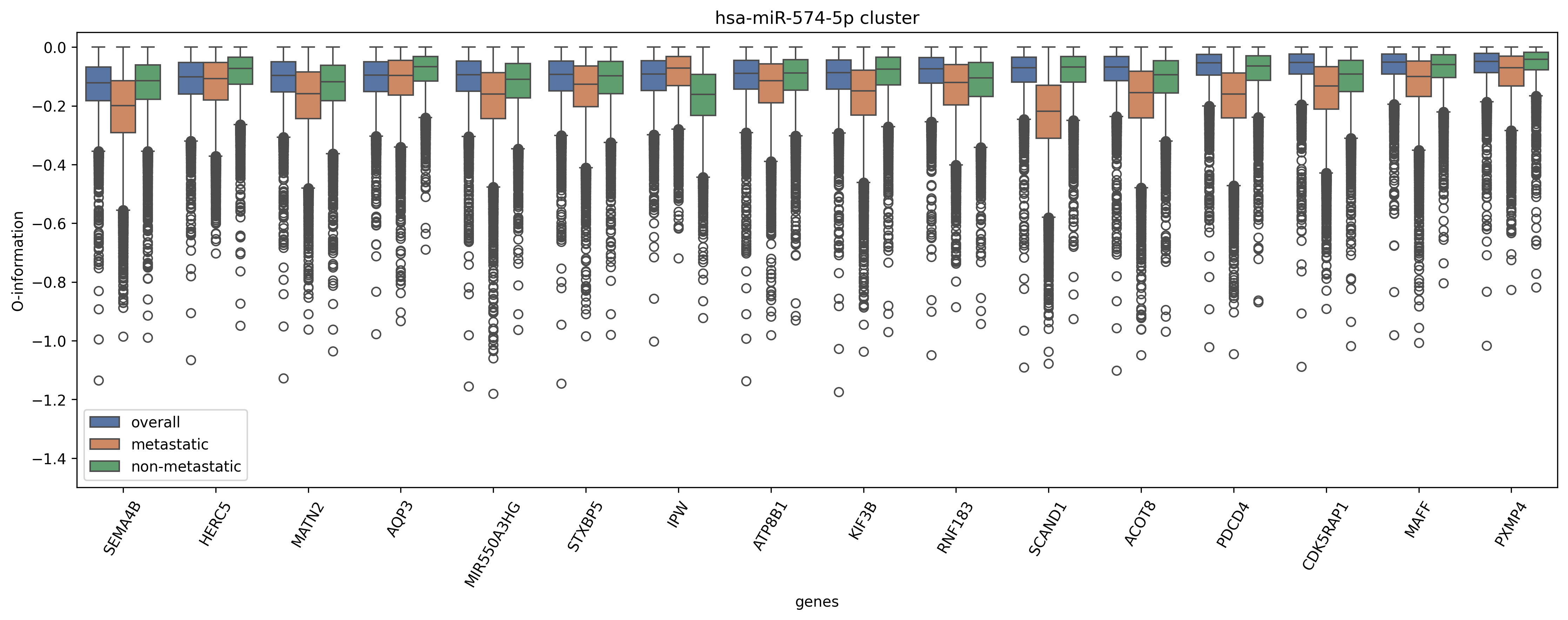}} 
\subfigure[]{\includegraphics[width=0.95\linewidth]{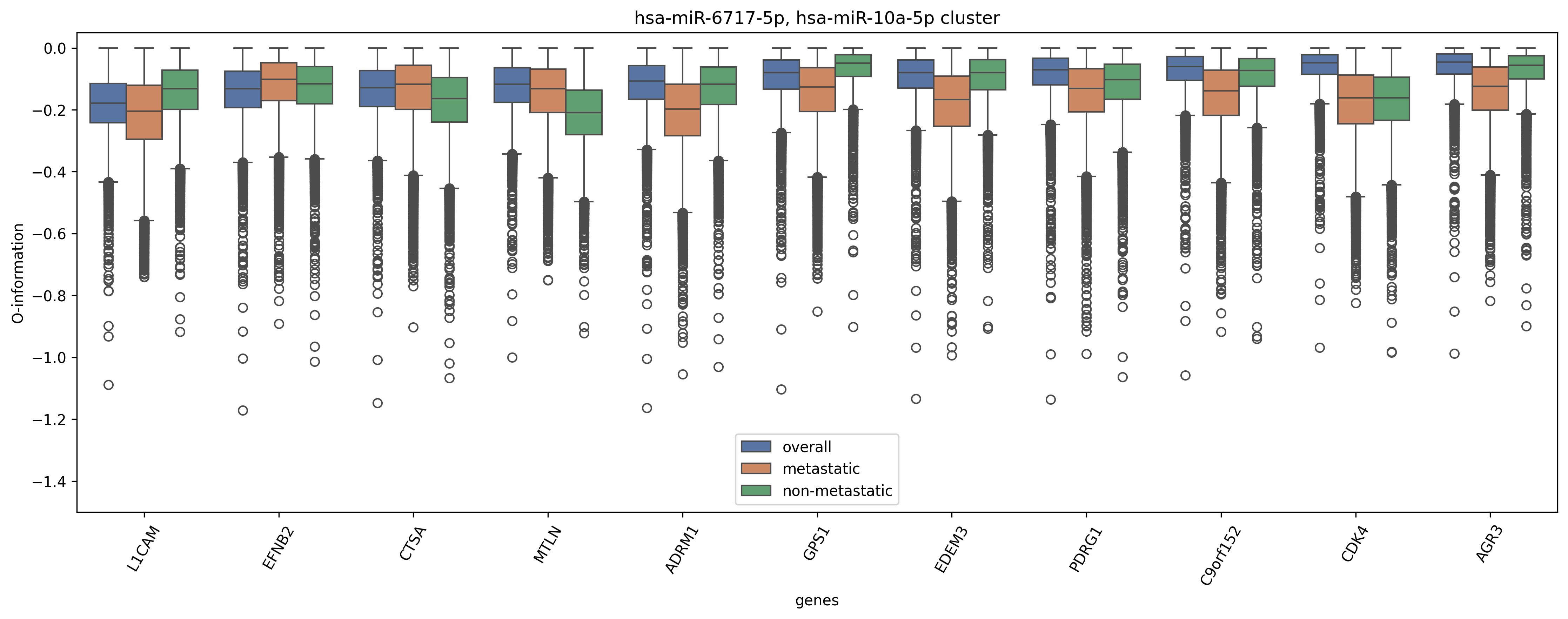}} 
\caption{Distribution of O-information values for triplets composed of genes from the RBM-derived cluster of hsa-miR-574-5p in panel (a) and from the RBM-derived cluster containing hsa-miR-6717-5p and hsa-miR-10a-5p in panel (b). Distributions are shown for the complete cohort (blue), metastatic samples (orange), and non-metastatic samples (green). Within each panel, genes are ordered from left to right according to the absolute value of the median O-information computed on the complete cohort.} \label{fig:oi_rbm} 
\end{figure}

To investigate whether the heterogeneous modules identified by the RBM-based approach also exhibit higher-order dependency structures, O-information was computed for all triplets involving one gene belonging to these clusters. The analysis was performed on the complete cohort and separately on metastatic and non-metastatic samples. Figures~\ref{fig:oi_rbm} summarize the distributions of negative O-information values obtained for the RBM-derived clusters containing hsa-miR-574-5p and the pair hsa-miR-6717-5p/hsa-miR-10a-5p, respectively. As in the Pearson-derived clusters, genes are ordered according to the absolute value of the median O-information observed in the complete cohort, with the medians remaining consistently below zero, across all genes and all patient groups. This observation suggests that the molecular relationships identified by the RBM are not adequately described by pairwise interactions alone but instead emerge from coordinated contributions involving all three variables in the triplet.

For the cluster containing hsa-miR-574-5p (Figure~\ref{fig:oi_rbm}(a)), the distributions are remarkably homogeneous across genes. Most median values lie within a relatively narrow interval, while the lower tails extend toward strongly negative values, in some cases approaching or exceeding $-1.0$. These extreme observations indicate the presence of subsets of triplets characterized by particularly strong synergy. Notably, this behavior is observed for almost all genes in the cluster, including both genes identified exclusively by the RBM framework and genes shared with the Pearson-derived analysis, suggesting that synergistic organization is a widespread property of the entire module rather than the effect of a few isolated variables. When comparing metastatic and non-metastatic samples, the overall shape of the distributions remains largely preserved. The metastatic subgroup shows modest shifts toward more negative values for some genes, although the overall distributional structure remains highly similar between the two clinical groups. Therefore, the observed differences are quantitative rather than qualitative, and both patient groups maintain the same synergistic organization. This finding suggests that the higher-order structure captured by the RBM is robust to patient stratification. A similar pattern emerges in the second RBM-derived cluster involving hsa-miR-6717-5p and hsa-miR-10a-5p (Figure~\ref{fig:oi_rbm}(b)). Compared with the Pearson-derived clusters, the distributions appear particularly compact around their central tendency while simultaneously retaining extended negative tails. This combination suggests the coexistence of a stable background level of synergy shared across many triplets together with a smaller number of highly synergistic molecular configurations. Another notable observation is the relatively limited variability of median O-information across genes within the RBM-derived modules. Whereas individual genes differ in the extent of their lower-tail outliers, the central portions of the distributions remain strikingly similar. This uniformity suggests that the latent factors learned by the RBM capture a coherent multivariate organization involving a substantial fraction of the variables composing each cluster. In other words, the synergistic structure appears to be distributed across the module rather than concentrated around a small number of hub genes. 

A noteworthy exception for both Pearson- and RBM-derived modules is represented by the triplet involving the microRNAs hsa-miR-7975 and hsa-miR-7977, which systematically appears as an extreme synergistic outlier across all analyzed genes. In all cases, the corresponding O-information values are smaller than $-3.0$, indicating a substantially stronger degree of synergy than that observed for the remaining triplets.

Taken together, these results indicate that the clusters identified through the RBM framework are characterized by pervasive synergistic higher-order interactions. The persistence of negative O-information values across nearly all genes, together with the stability of the distributions between metastatic and non-metastatic samples, supports the view that the latent-space approach captures coordinated molecular structures extending beyond pairwise associations. This finding is particularly relevant because the RBM methodology does not rely on direct gene--miRNA correlations; instead, it reconstructs relationships through shared latent representations. The observed predominance of synergy therefore provides additional evidence that the RBM-derived clusters reflect genuine multivariate regulatory organization rather than simple collections of pairwise interactions.

Remarkably, despite being generated through fundamentally different procedures, both the Pearson- and RBM-derived clusters exhibit a clear behavior suggesting that the molecular modules identified by the two approaches are characterized by higher-order synergistic organization, indicating that the collective behavior of genes and microRNAs cannot be fully explained by pairwise associations alone. The result is particularly noteworthy for the Pearson-derived clusters, which originate from pairwise correlation analysis, yet still reveal substantial multivariate synergistic structure once community-level organization is considered.



 

\section*{Discussion}


The integration of heterogeneous molecular data has become a central challenge in computational biology, particularly in oncology, where disease phenotypes emerge from coordinated interactions across multiple regulatory layers rather than from the action of isolated molecular entities. Multi-omics integration approaches have gained increasing importance because the joint analysis of different molecular layers can reveal biological relationships that remain hidden when individual omics datasets are considered separately \cite{huang2017more,argelaguet2018multiomics,bersanelli2016methods}. In recent years, numerous strategies have been proposed to integrate transcriptomic and post-transcriptional information, including correlation-based network reconstruction, graph-theoretical methods, machine learning approaches, and deep learning models \cite{huang2017more,argelaguet2018multiomics}. Nevertheless, identifying biologically meaningful multi-omics modules remains difficult because of the high dimensionality of molecular datasets, the limited number of available samples, and the complex nonlinear relationships that characterize biological systems. 

Many existing approaches for gene-miRNA integration rely primarily on pairwise association measures, such as Pearson or Spearman correlation coefficients, mutual information, or target prediction databases. While these methods have been widely employed for the reconstruction of regulatory networks, they are intrinsically limited to the analysis of direct relationships between pairs of variables. As a consequence, they may fail to capture collective behaviors emerging from the simultaneous interaction of multiple molecular components. Our Pearson-based pipeline follows this classical paradigm but enriches it through the use of weighted bipartite networks and community detection, allowing pairwise relationships to be analyzed within a broader network context. The biological rationale underlying such approaches is supported by the well-established regulatory role of microRNAs in post-transcriptional gene regulation \cite{bartel2004micrornas,filipowicz2008mechanisms}. 

The results obtained from the Pearson-derived clusters demonstrate that, although the initial interaction matrix is constructed exclusively from pairwise anticorrelations, the resulting communities exhibit a markedly synergistic higher-order organization. These negative O-information values indicate that the behavior of the identified modules cannot be fully reduced to the direct gene-miRNA relationships from which they originated. Instead, the interaction structure generated through network construction and community detection appears to reveal collective dependencies involving multiple molecular components simultaneously. This observation suggests that graph-based community detection may recover biologically relevant organizational principles that are only partially visible at the level of pairwise associations. More generally, it is consistent with the network medicine perspective, according to which pathological phenotypes emerge from the collective organization of molecular networks rather than from isolated molecular alterations \cite{barabasi2011network,newman2010networks}. 

A growing body of literature has highlighted the potential of learning techniques for multi-omics integration \cite{huang2017more}. In particular, representation-learning approaches seek to transform high-dimensional molecular measurements into lower-dimensional latent spaces capable of capturing hidden biological structures \cite{argelaguet2018multiomics}. RBMs belong to this family of generative models and have previously been applied to gene expression analysis, feature extraction, dimensionality reduction, and cancer subtype identification \cite{ackley1985learning,hinton2002training,hinton2010guide,fischer2012introduction}. Compared with traditional pairwise approaches, RBMs have the advantage of learning dependencies indirectly through shared latent variables, thereby enabling the identification of relationships that may not be detectable through direct statistical association alone. 

The RBM-based framework developed in this work extends this idea by using the latent structure learned by the model to infer candidate gene-miRNA interactions. Rather than estimating relationships directly from expression profiles, interactions emerge from the joint contribution of genes and microRNAs to common hidden factors. Furthermore, the O-information results revealed that the RBM-derived modules are characterized by pervasive synergistic interactions, with distributions remarkably homogeneous across genes and largely preserved across metastatic and non-metastatic samples. These findings suggest that latent-variable models may be particularly suitable for uncovering regulatory modules whose organization is distributed across multiple molecular levels. 


The comparison between the two methodologies is particularly informative because, although they share the same objective, they derive information about gene-miRNA relationships in fundamentally different ways. In the Pearson-based strategy, each heterogeneous gene-miRNA pair is considered separately, and the corresponding correlation coefficient is computed through a direct comparison of the two expression profiles. The resulting information is therefore local, because each relationship is evaluated independently of the behavior of the remaining molecular variables, and linear, because the Pearson coefficient captures only the linear component of the joint variation between the two profiles. Consequently, a pair can emerge as relevant only to the extent that its relationship produces an observable linear component in the original data space. The RBM-based approach follows a different rationale. Genes and microRNAs are represented jointly in the same visible layer, allowing the model to first learn a global latent space from the entire set of molecular variables. Information about individual gene-miRNA pairs is inferred only at a subsequent stage, through an analysis of the structure of the weights learned by the model. Thus, the relationship between a gene and a microRNA is not determined solely through a direct comparison of their expression profiles but is traced back to the roles played by the two variables with respect to shared latent factors learned from the joint organization of both molecular levels. The RBM-based procedure is therefore not restricted a priori to isolated pairwise linear associations and can, at least in principle, capture more articulated, potentially nonlinear and multivariate dependency structures. In this sense, it provides greater representational flexibility than the Pearson-based approach. Despite these methodological differences, both procedures converge toward modules characterized by negative O-information values. This convergence suggests that synergistic organization may represent a genuine characteristic of the underlying biological system rather than an artifact of a particular computational methodology.

From a biological perspective, the observation of negative O-information values is especially noteworthy. O-information was introduced precisely to distinguish between redundancy-dominated and synergy-dominated multivariate systems \cite{rosas2019oinformation}. While redundant systems are characterized by multiple variables conveying overlapping information, synergistic systems require the simultaneous observation of multiple variables for the complete information structure to emerge. In recent years, higher-order interactions have attracted increasing attention in the study of complex systems, where pairwise descriptions are often insufficient to explain the observed dynamics \cite{battiston2021physics}. The pervasive synergy observed in the present study suggests that gene expression and microRNA regulation cooperate through coordinated mechanisms that cannot be fully understood by considering single molecules or isolated pairwise interactions. 

The observation of pervasive synergy is also consistent with recent findings in information theory and complex systems demonstrating that important system-level functions often emerge from collective interactions rather than from individual components \cite{mediano2021towards,battiston2021physics}. Similar synergistic organizational principles have been reported in biological and neural systems, where relevant information is distributed across multiple interacting elements \cite{luppi2022synergistic, Camino-Pontes2025}. In the context of colorectal cancer, the present results suggest that the regulatory architecture underlying metastatic status may similarly rely on distributed gene-miRNA interactions rather than on isolated molecular markers. 

An additional aspect worth emphasizing is the behavior of the O-information distributions after stratification into metastatic and non-metastatic samples. Although the overall synergistic character of the identified modules is maintained, several genes exhibit noticeable shifts in the position and dispersion of their distributions, suggesting changes in the strength and organization of higher-order interactions across clinical groups. These observations indicate that metastatic progression may be associated with a partial reconfiguration of the underlying synergistic structure, even when the dominant information-sharing mechanism remains unchanged. While the present dataset does not allow definitive conclusions, the emerging distributional shifts warrant further investigation, as they may reflect differences in regulatory programs associated with disease progression and metastatic potential.

Several limitations should nevertheless be acknowledged. First, the analyses were performed on a single public cohort, and therefore the generalizability of the identified modules should be assessed using independent datasets. Second, the interpretation of inferred interactions remains statistical rather than causal. In particular, the RBM-based interaction strengths derive from latent representations learned by the model and should not be interpreted as direct evidence of regulatory mechanisms. Finally, although O-information provides valuable insight into higher-order dependencies \cite{rosas2019oinformation}, it does not by itself identify the biological processes responsible for the observed synergistic patterns. 

Despite these limitations, the proposed framework demonstrates the potential of combining machine learning, graph theory, and information-theoretic analysis for multi-omics integration. By coupling bipartite community detection with latent-variable modeling and higher-order interaction analysis, the method identifies molecular modules that extend beyond conventional pairwise descriptions. The convergence of network-based and RBM-based approaches toward pervasive synergistic structures further supports the relevance of higher-order organization in gene-miRNA regulatory systems and highlights the value of integrating multiple computational perspectives when investigating complex diseases such as colorectal cancer.

\section*{Methods}


\subsection*{Network Modeling and Community Detection} 

The heterogeneous molecular relationships identified by both analytical pipelines were represented and analyzed using graph-theoretical tools. Since the objective of the study was to identify groups of genes and microRNAs characterized by strong inter-layer connectivity, the interaction structures generated by the two methods were modeled as weighted bipartite networks and subsequently partitioned through community detection. 

\subsubsection*{Weighted Bipartite Graph Representation} 

\begin{figure}[!t] \centering \includegraphics[width=1\linewidth]{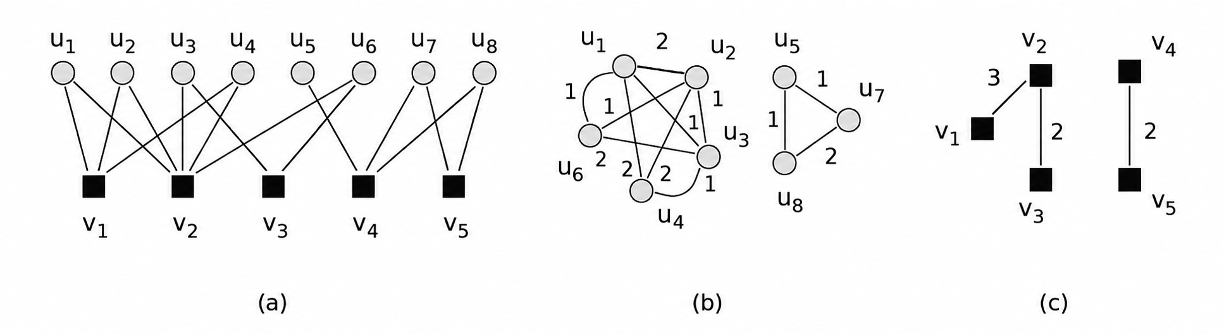} \caption{Bipartite graph (a) and the corresponding projections onto the node sets \(U\) (b) and \(V\) (c). Edge weights in the projected graphs represent the number of shared neighbors in the opposite partition, thereby quantifying indirect connections between nodes that are not directly linked in the original bipartite network.} \label{fig:bipartite_structure}\end{figure}

A graph is formally defined as a pair \( G=(\mathcal{N},\mathcal{L}), \) where \(\mathcal{N}\) denotes the set of nodes and \(\mathcal{L}\) the set of edges connecting them \cite{Diestel2017,EstradaKnight2015}. In the present work, the graph structure arises naturally from the integrative analysis of two molecular layers. Nodes correspond to biological variables, whereas edges represent inferred relationships between genes and microRNAs. Because interactions are searched exclusively between the two molecular levels, the resulting networks are naturally represented as bipartite graphs \cite{Latora2017}. Let \( U=\{m_1,m_2,\ldots,m_p\} \) denote the set of microRNAs and \( V=\{g_1,g_2,\ldots,g_q\} \) the set of genes. The graph is therefore defined as \( G=(U,V,E), \) where edges are allowed only between nodes belonging to different partitions. Consequently, gene--gene and miRNA--miRNA links are not present by construction. Unlike binary networks, where an edge only indicates the presence or absence of a relationship, the interactions considered here are associated with a numerical intensity measure. The resulting networks are therefore weighted \cite{Latora2017,Barrat2004}. If \(w_{ij}\) denotes the weight associated with the interaction between microRNA \(m_i\) and gene \(g_j\), the strength of a node is defined as the sum of the weights of its incident edges: \( s_i=\sum_j w_{ij}. \) Node strength extends the concept of degree by taking into account not only the number of connections associated with a node but also their intensity. Figure~\ref{fig:bipartite_structure} illustrates the general structure of a weighted bipartite network. 

\subsubsection*{Biadjacency Matrix Representation} 

For computational purposes, the bipartite network was represented through its weighted biadjacency matrix \cite{Latora2017,EstradaKnight2015}. Let \(p\) and \(q\) denote the number of microRNAs and genes, respectively. The weighted biadjacency matrix \( B^{(w)} \in \mathbb{R}^{p \times q} \) contains the interaction weights between the two molecular layers: \[ B_{ij}^{(w)} = \begin{cases} w_{ij}, & \text{if an interaction exists between } m_i \text{ and } g_j,\\ 0, & \text{otherwise}. \end{cases} \] Unlike a conventional adjacency matrix, the biadjacency matrix directly encodes only the interactions between the two partitions and therefore provides a compact representation of the heterogeneous network structure. The matrices generated by the Pearson- and RBM-based approaches were therefore interpreted as weighted biadjacency matrices describing the interaction architecture between genes and microRNAs. 

\subsubsection*{Community Detection} 

The objective of the network analysis was the identification of communities, namely groups of nodes more strongly connected among themselves than expected under an appropriate random reference model \cite{Fortunato2010,FortunatoHric2016}. In the context of bipartite biological networks, communities correspond to heterogeneous modules composed simultaneously of genes and microRNAs exhibiting stronger interaction patterns than expected by chance. Such modules may represent coordinated molecular programs involving both transcriptional and post-transcriptional regulatory layers. The quality of a network partition was evaluated through modularity, which measures the excess of observed connections within communities relative to a degree-preserving null model \cite{NewmanGirvan2004,Newman2006Modularity}. 

\subsubsection*{Weighted Bipartite Modularity} 

Because the networks analyzed in this study are both weighted and bipartite, community detection was based on Barber's weighted bipartite modularity formulation \cite{Barber2007}. Let \(B^{(w)}\) denote the weighted biadjacency matrix and let \( w=\sum_{i\in U}\sum_{j\in V} B_{ij}^{(w)} \) represent the total weight of the network. The strengths of microRNA and gene nodes are respectively given by \( s_i^{U}=\sum_{j\in V} B_{ij}^{(w)} \) and \( s_j^{V}=\sum_{i\in U} B_{ij}^{(w)}. \) Given a partition \(\mathcal{C}\) of the network into communities, the weighted bipartite modularity is defined as 
\begin{equation}
    Q_b^{(w)}(\mathcal{C}) = \frac{1}{w} \sum_{i\in U} \sum_{j\in V} \left[ B_{ij}^{(w)} - \frac{s_i^U s_j^V}{w} \right] \delta(c_i,c_j), 
\end{equation} 
where 
\begin{equation}
    \delta(c_i,c_j) = \begin{cases} 1, & \text{if } c_i=c_j,\\ 0, & \text{otherwise}. 
\end{cases}
\end{equation}
The first term quantifies the observed interaction strength between a microRNA and a gene, whereas the second term corresponds to the interaction expected under a bipartite null model preserving node strengths. Consequently, positive values of modularity indicate the presence of communities characterized by stronger inter-layer connectivity than expected at random. Importantly, the bipartite formulation preserves the biological distinction between genes and microRNAs and avoids introducing artificial within-layer connections during optimization. 

\subsubsection*{Louvain Optimization} 

\begin{figure}[!t] 
\centering 
\includegraphics[width=0.95\linewidth]{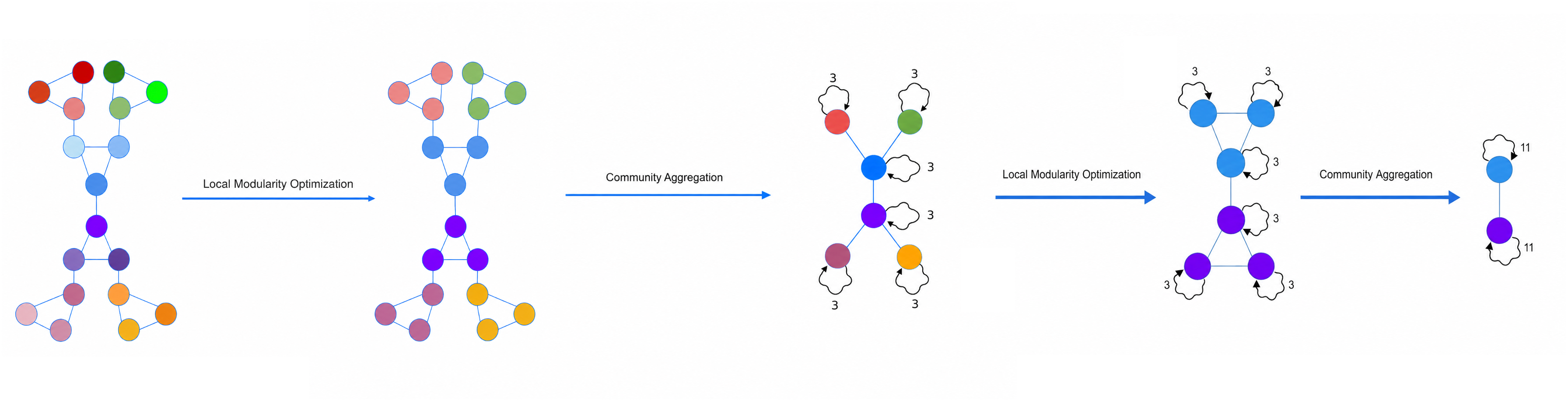}
\caption{Local modularity maximization phase of the Louvain algorithm, with community aggregation phase of the Louvain algorithm and multilevel optimization procedure.} \label{fig:louvain_multilevel} \end{figure} 

Community detection was performed using the Louvain algorithm \cite{Blondel2008}, a greedy multilevel optimization procedure widely adopted for large biological networks because of its favorable balance between solution quality and computational efficiency. The method consists of two iterative phases. In the first phase, each node is initially assigned to its own community. Nodes are subsequently visited one at a time, and the variation in modularity produced by moving the node to each neighboring community is evaluated. The node is reassigned whenever the move increases the modularity value. This process is repeated until no additional improvement can be achieved. 

The second phase aggregates the communities obtained in the previous step into super-nodes. The resulting graph preserves the connectivity information between communities through weighted edges and self-loops, generating a compressed representation of the original network. 

The two phases are iteratively repeated until no further increase in weighted bipartite modularity is observed. The resulting partition corresponds to a locally optimal community structure. Figure~\ref{fig:louvain_multilevel} illustrates the multilevel nature of the procedure. 

In this study, the Louvain algorithm was applied independently to the weighted bipartite networks generated by the Pearson-based and RBM-based approaches. The communities identified by this procedure constituted the initial heterogeneous molecular modules subsequently subjected to feature-selection and biological validation analyses.

\subsection*{Kraskov-Stögbauer-Grassberger nearest-neighbor method}

The estimation of entropies is performed using the Kraskov-Stögbauer-Grassberger (KSG) nearest-neighbor estimator \cite{kraskov2004estimating, technologies13100438}. The method provides a nonparametric framework for quantifying statistical dependencies directly from data, avoiding explicit density estimation. Starting from the Shannon entropy of a continuous random variable \(X\), entropy can be interpreted as the average logarithmic surprise associated with the underlying probability density. Rather than estimating this density globally, the KSG approach exploits local geometric properties of the sampled data through nearest-neighbor statistics. For each realization \(x_i\) in a sample of size \(T\), the distance \(\varepsilon(i)/2\) to its \(k\)-th nearest neighbor is computed, with \(k \ll T\) to ensure a reliable local estimate. We choose $k=5$ in our analysis. Assuming that the probability density is approximately constant within the neighborhood of \(x_i\), the probability mass enclosed by a ball of radius \(\varepsilon(i)/2\) can be related to the local density and the volume of the corresponding \(d\)-dimensional neighborhood. By averaging over all sample points and exploiting the known distribution of nearest-neighbor distances, one obtains an entropy estimator involving the logarithm of the local neighborhood sizes together with finite-sample corrections expressed through the digamma function. The resulting estimator is particularly well suited for high-dimensional and nonlinear datasets. The same nearest-neighbor framework is used to estimate mutual information between two variables \(X\) and \(Y\). A joint variable \(W=(X,Y)\) is constructed and embedded in a space of dimension \(2d\), where nearest-neighbor distances are evaluated. The joint entropy is estimated from these distances, while the marginal entropies are obtained by counting the number of points contained within the same neighborhood radius when projected onto the \(X\) and \(Y\) subspaces. These counts, denoted by \(N_x(i)\) and \(N_y(i)\), account for local density fluctuations and effectively replace the fixed neighborhood size \(k\) in the marginal entropy estimators. This procedure yields a bias-reduced expression for mutual information that depends only on digamma functions of the local neighbor counts, providing a robust measure of statistical dependence between the two variables. Finally, the methodology is extended to conditional mutual information, \( I(X,Y|Z), \) which quantifies the dependence between \(X\) and \(Y\) after conditioning on a third variable \(Z\). In this case, nearest-neighbor distances are determined in the full \((X,Y,Z)\) space, while neighbor counts are evaluated in the projected \((X,Z)\), \((Y,Z)\), and \(Z\) subspaces. Combining the corresponding entropy contributions leads to a compact estimator involving only digamma functions of these local counts \cite{frenzel2007partial}. The resulting conditional mutual information estimator preserves the nonparametric character of the KSG framework and enables the detection of direct dependencies while filtering out indirect correlations mediated by the conditioning variable.

\bibliography{sample}




\section*{Funding Declaration}

This research was supported by the P.N. RIC 2021–2027 Call D.D. 307/2025, Action 1.1.2, Title project ‘Omics and Medicine for New Intelligent Applications – Biomedical Research and Innovation from THE to Develop Growth and Excellence in the South’ – MI 0002309— Project ID QIIR112\texttt{\_}00059,  CUP: B99H26000500007, co-funded by the European Union – European Regional Development Fund (ERDF/ FESR). 

\section*{Author contributions statement}


Conceptualization: AR, DP, GS, AM; Software: AR, DP; Data Curation: AR, GS, EP; Methodology: AR, DP; Formal analysis and investigation: AR, DP; Visualization: AR, DP; Funding acquisition: RB, SS, ST, NA, AM; Resources: AM, NA; Supervision: DP, GS, EP, AM; Writing - original draft preparation: AR, DP; Writing - review and editing: AR, DP, GS, EP, VS, SS, ST, RB, AM, NA.

\section*{Data Availability}

Data are publicly available in the NCBI Gene Expression Omnibus (GEO) under accession number \href{https://www.ncbi.nlm.nih.gov/geo/query/acc.cgi?acc=GSM2179209}{GSM2179209}.

\section*{Additional information}

The authors declare no competing interests.





\end{document}